\documentclass[11pt]{article}

\usepackage[margin=1in]{geometry}
\usepackage{amsmath, amssymb, bm}
\usepackage{graphicx}
\usepackage{siunitx}
\usepackage{booktabs}
\usepackage[numbers,super,sort&compress]{natbib}
\usepackage[colorlinks=true,citecolor=blue,linkcolor=blue,urlcolor=blue]{hyperref}
\usepackage{xcolor}
\usepackage{placeins}

\graphicspath{{figs/}}

\newcommand{\dd}{\mathrm{d}}

\title{\textbf{Nanophotonic Squeezers and High-bandwidth Photodetectors for Ultrafast  Quantum Computation}}

\author{ Michael S. Bullock$^{1,5}$, Parash Thapalia$^{2}$, Mohammadhassan Maghsoudian$^{7}$,\\ Aditya Tripathi$^{1}$, Kazuki Hirota$^{1}$, Pooja Kulkarni$^{2}$, Jaber Balalhabashi$^{4}$,\\ Robert Kwolek$^{1}$, Xiangwen Guo$^{7}$, Shion Eto$^{1}$,
Rintaro Tsuchida$^{1}$,  \\
Andreas Beling$^{7}$, Sasan Fathpour$^{2,6}$, and Rajveer Nehra$^{1,3,4,5,\ast}$}

\begin{document}
\maketitle \begin{center} \small $^{1}$Department of Electrical and Computer Engineering, University of Massachusetts Amherst, Amherst, Massachusetts 01003, USA\\ $^{2}$CREOL, The College of Optics and Photonics, University of Central Florida, Orlando, Florida 32816, USA\\ $^{3}$Department of Physics, University of Massachusetts Amherst, Amherst, Massachusetts 01003, USA\\ $^{4}$Materials Science and Engineering Graduate Program, University of Massachusetts Amherst, Amherst, Massachusetts 01003, USA\\ $^{5}$Manning College of Information and Computer Sciences, University of Massachusetts Amherst, Amherst, Massachusetts 01003, USA\\
{$^{6}$ Department of Electrical and Computer Engineering, University of Central Florida, Orlando, FL 32816, USA}\\ $^{7}$Department of Electrical and Computer Engineering, University of Virginia, Charlottesville, VA 22904, USA
\\[1.5mm] $^{\ast}$E-mail: \texttt{rajveernehra@umass.edu} \end{center} \vspace{1mm}

\begin{abstract}
\noindent
Photonic quantum information processors offer the prospect of operating at clock rates governed by optical rather than electronic bandwidth. In practice, this advantage is often relinquished at the measurement stage, where photodetection, electronic processing, and feedforward impose substantial bandwidth and latency constraints. All-optical continuous-variable architectures offer an alternative paradigm in which parametric interactions enable quantum state generation, gates, measurements, and feedforward while keeping information predominantly within the optical domain~\cite{ralph1999}. Here, we establish thin-film lithium niobate (TFLN) as a promising platform for this architecture by demonstrating its key nonlinear and detection building blocks. We demonstrate a nanophotonic circuit integrating an on-chip pump filter with a sidewall-poled traveling-wave optical parametric amplifier, exhibiting a gain bandwidth of $\sim$\SI{10}{THz}. Off-chip homodyne detection yields a maximum squeezing of $-0.8 \pm 0.1$~dB and anti-squeezing of $+20.8 \pm 0.1$~dB. By independently measuring propagation and facet losses and phase noise, we obtain a phase-sensitive gain of $+29.0$~dB and a noise figure of \SI{0.05}{dB}. We further demonstrate heterogeneously integrated modified uni-traveling-carrier photodiodes with a quantum efficiency of $57\%$ and a 3-dB bandwidth of \SI{37}{GHz}.
A component-level noise model based on these measured parameters projects an all-optical teleportation fidelity of $0.94$ for coherent states and $0.78$ for even cat states with $|\alpha|^2 = 2$, against $0.55$ for electronic feedforward at the integrated detection efficiency, with homodyne detection assisted by phase-sensitive amplification raising that efficiency from $57\%$ to an effective $98\%$.
Our results position TFLN as a platform for all-optical quantum information systems across computing, communication, and sensing applications.
\end{abstract}

\section*{Introduction}
Continuous-variable (CV) photonic processors combine room-temperature operations with temporal and spectral multiplexing, offering a scalable platform for measurement-based quantum computation (MBQC). Demonstrations include deterministic generation of cluster states with millions of entangled modes, high-clock-rate computation, and quantum computational advantage through boson sampling~\cite{yokoyama2013, asavanant2022, larsen2019, madsen2022, roh2025generation, chen2014experimental, roslund2014wavelength}. However, the extraordinary scale of tabletop experiments has not translated to integrated systems, which have largely been limited to silicon photonics~\cite{larsen2025, jia2026monolithic, adcock2019programmable}. The central challenge is to build an integrated platform that can generate, process, and measure without sacrificing the accessible quantum-optical bandwidth and measurement quality.  In particular, CV-MBQC benefits from these features: gates are executed by measurements on cluster states followed by feedforward~\cite{gottesman1999,bartlett2003,gu2009}, while the resource state itself can be generated sequentially~\cite{yokoyama2013,asavanant2019,larsen2019}. Consequently, the architecture, in principle, allows multiplexing bandwidth to set both the scale and the computational clock rates.

Traveling-wave optical parametric amplifiers (OPAs) are attractive in this regard, supporting degenerate squeezing over tens of terahertz~\cite{kashiwazaki2020,nehra2022,kashiwazaki2023}. Crucially, these devices can serve as more than a squeezed light sources --- the fundamental resource for CV-MBQC. High-gain phase-sensitive OPAs can amplify a selected quadrature to macroscopic power levels to enable classical feedforward directly in the optical domain~\cite{ralph1999,yamashima2025, eldan2026multiplexed}. Moreover, pulsed squeezers are critical to non-Gaussian state generation; more recently, silicon nitride chip-integrated generation of Gottesman-Kitaev-Preskill qubits~\cite {larsen2025} and boson sampling demonstrations of quantum advantage~\cite{madsen2022, liu2026gaussian}.
Yet these advances expose a systems-level bottleneck: resonator-based single-mode squeezers have limited bandwidth, non-Gaussian state preparation remains probabilistic~\cite{larsen2025, konno2024logical}, and measurement-based gates ultimately rely on optoelectronic feedforward. As a result, demonstrated clock rates remain orders of magnitude below the accessible bandwidth advantage~\cite{asavanant2022, asavanant2021time}.

Although OPAs can implement all-optical feedforward~\cite{ralph1999}, ultrafast MBQC ultimately requires equally fast field measurements traditionally performed with bandwidth-limited homodyne detectors~\cite{tasker2021,bruynsteen2021integrated}.
Recent advances in integrated photodetection have pushed homodyne into the gigahertz regime with compromised detection efficiency~\cite{tasker2021,bruynsteen2021integrated}, yet harnessing the bandwidth of traveling-wave devices requires waveguide-integrated detectors operating at tens to hundreds of gigahertz with near-unity efficiency. Phase-sensitive pre-amplification provides a way around the quantum efficiency and bandwidth trade-off: by amplifying the measured quadrature before photodetection, a high-gain OPA suppresses the penalty associated with detector inefficiency and electronic noise, allowing the effective homodyne efficiency to approach unity while preserving the bandwidth~\cite{inoue202243,shaked2018,nehra2022, williams2025, kalash2023}. Additionally, pre-amplification provides loss-tolerant quadrature measurement while enabling spectrally multiplexed measurements using telecommunications WDM technology, supporting computational clock rates potentially approaching the THz regime~\cite{williams2025, eldan2026multiplexed}. Bringing these capabilities together on a common nanophotonic platform would open a new form of information processing—one that preserves the intrinsic scalability of optical multiplexing and ultrafast computation.

Thin-film lithium niobate (TFLN) is a compelling platform to bring these functions together~\cite{zhu2021,boes2023}. Its strong second-order ($\chi^{(2)}$) nonlinearity, high-quality quasi-phase matching, and dispersion engineering enable OPAs offering large gain over ultrabroad bandwidths~\cite{nehra2022,stokowski2023,ledezma2022,jankowski2022,dean2026low}. At the same time, low-loss waveguides, high-speed electro-optic switching, and heterogeneous integration provide the complementary components for linear processing, routing, feedforward, and efficient photodetection~\cite{wang2018_1, arab2023thin, zhu2021}. The convergence of these capabilities will enable an integrated architecture in which quantum information can be generated, processed, and measured predominantly in the optical domain, rather than repeatedly transferred to the electrical domain~\cite{yamashima2025,suzuki2026,eldan2026multiplexed,nehra2026all}.

Here, we demonstrate the key nonlinear, pump-filtering, and detection resources for this architecture on TFLN. We rigorously characterize the nonlinear performance of quasi-continuous-wave (quasi-CW) pumped, sidewall-poled OPAs through classical and quantum measurements for parametric gain and ultra-broadband squeezed light generation.  Crucially, rather than treating optical loss and phase noise as free fitting parameters, we independently constrain the device model through bidirectional nonlinear measurements of the individual facet losses~\cite{tripathi2026,bullock2026cleo}, propagation-loss measurements using resonators of nominally identical waveguides, and interferometric measurements of phase fluctuations. We measure a maximum squeezing of $-0.8 \pm 0.1$~dB and anti-squeezing of $+20.8 \pm 0.1$~dB with off-chip BHD. From these measurements, we estimate a phase-sensitive gain of $+29.0$~dB, validated by independent phase-insensitive amplification measurements, and a phase-sensitive amplification (PSA) with a noise figure (NF) of \SI{0.05}{dB}. We further demonstrate heterogeneously integrated modified uni-traveling-carrier (MUTC) photodiodes~\cite{guo2022} coupled directly to TFLN waveguides, achieving an on-chip responsivity of \SI{0.71}{A/W}, corresponding to a quantum efficiency of $57\%$, together with a 3-dB bandwidth of \SI{37}{GHz}.

Together, these components enable an on-chip teleportation gate with all-optical feedforward~\cite{ralph1999}.
Propagating the measured device parameters through a component-level noise model of the circuit, we project a coherent-state fidelity of $0.94$ for this gate, compared with $0.55$ for the same circuit without pre-amplification in homodyne measurements.
With measured pre-amplification gain in our OPAs, the effective efficiency of integrated photodiodes in PSA-assisted homodyne detection increases from $57\%$ to $98\%$. The same channel teleports even cat states with $|\alpha|^2 = 2$ with a fidelity of $0.78$ and supports a squeezed-cat encoded qubit, with optimized squeezing, at a logical error rate of $5.0\times 10^{-2}$ per gate.

\section*{Results}

\subsection*{Squeezed-light generation, filtering and photodetection}

\begin{figure}[!tb]
\centering
\includegraphics[width=0.9\linewidth]{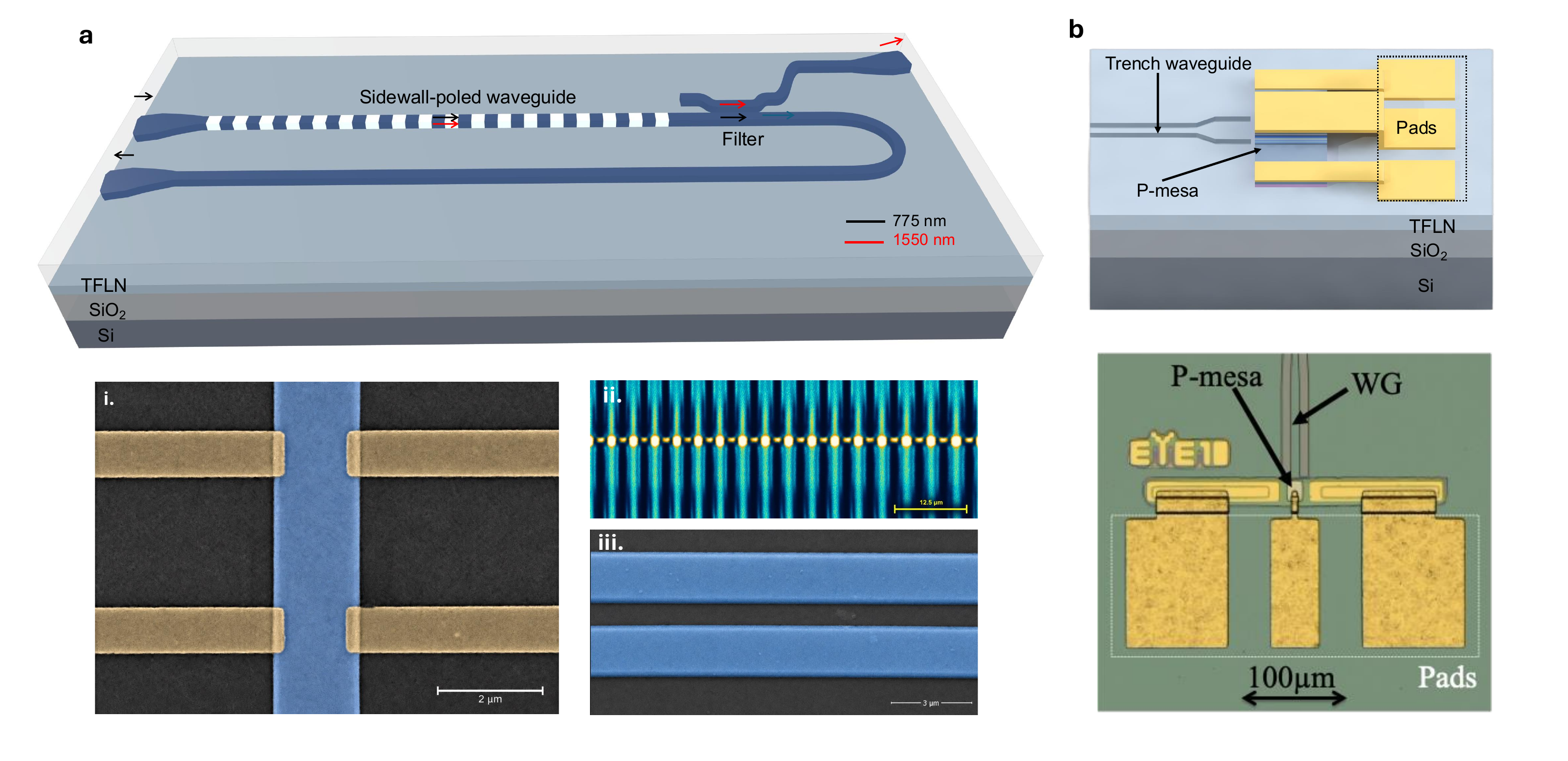}
\caption{{\bf Integrated devices for ultrafast quantum information processors.} {\bf a}, Schematic of the squeezer circuit.
The periodically sidewall-poled ridge waveguide is pumped at the second-harmonic (SH) to generate squeezed vacuum at the fundamental harmonic (FH) near \(1550~\mathrm{nm}\). An integrated wavelength-selective filter separates the two fields: the \(1550~\mathrm{nm}\) squeezed vacuum is routed to the output port on the right, while the residual \(775~\mathrm{nm}\) pump is guided through toward a separate port on the input side and used for calibrations.
{\bf i}, False-colored SEM image of sidewall electrodes.
{\bf ii}, Confocal microscopy image of periodically poled domains showing a near 50:50 uniform duty cycle and depth poling.
{\bf iii}, False-colored SEM image of the coupling region in the FAQUAD-optimized pump filter.
{\bf b}, Top: Schematic of the heterogeneously integrated modified uni-traveling carrier (MUTC) photodiode bonded onto the TFLN waveguide, from where the light couples evanescently into the absorber.
{\bf b}, Bottom:  Optical microscope image of the fabricated photodiode with electroplated RF probe pads.}
\label{fig:device}
\end{figure}

Figure~\ref{fig:device} shows the demonstrated nonlinear and photodetection building components. In the squeezer circuit (Fig.~\ref{fig:device}a), a 775-nm pump drives degenerate parametric downconversion in an adaptively sidewall-poled ridge waveguide ($L = 1.5$ cm) fabricated on an x-cut 500-nm-thick film, generating squeezed vacuum near 1,550 nm. A wavelength-selective fast quasi-adiabatic driving (FAQUAD)-optimized filter~\cite{kwolek2026ultra} then separates the two fields, routing the squeezed vacuum to the output while directing the residual SH pump to a separate port for calibration, with a simulated signal loss of \SI{0.07}{dB} and pump extinction of \SI{11}{dB} as designed (Supplementary Section~S7). Figure~\ref{fig:device}a(i,ii) shows a false-colored SEM of the precisely aligned sidewall electrodes and a confocal second-harmonic microscope image of the poled region, respectively, confirming uniform, high-quality domain inversion over centimeter-scale interaction lengths. Figure~\ref{fig:device}a(iii) shows the false-colored SEM image of the wavelength-selective filter, showing well-separated waveguides required for controlled adiabatic coupling. In the sidewall-poling process, the poling electrodes are patterned to match the as-fabricated waveguide geometry, enabling high-yield quasi-phase matching at the target wavelengths. Because domain inversion occurs after waveguide etching, this approach also avoids domain-dependent differential etching, reducing sidewall corrugation-induced losses associated with conventional pole-before-etching processes~\cite{Franken2026,tripathi2026}. The detection interface (Figure~\ref{fig:device}b) combines a tapered TFLN trench waveguide with a heterogeneously integrated modified uni-traveling-carrier photodiode (PD) using a thin SU-8 layer as the adhesive layer. The light couples into the PD absorber region based on InGaAs/InP, and the high-speed electrical signal is extracted through electroplated RF pads, as shown in Fig.~\ref{fig:device}b, bottom. Details on waveguide fabrication, poling, and photodetector fabrication are provided in the Methods.  \\

\subsection*{TFLN OPAs Performance: Squeezing and Parametric Gain}
\begin{figure}
\centering
\includegraphics[width=0.78\linewidth]{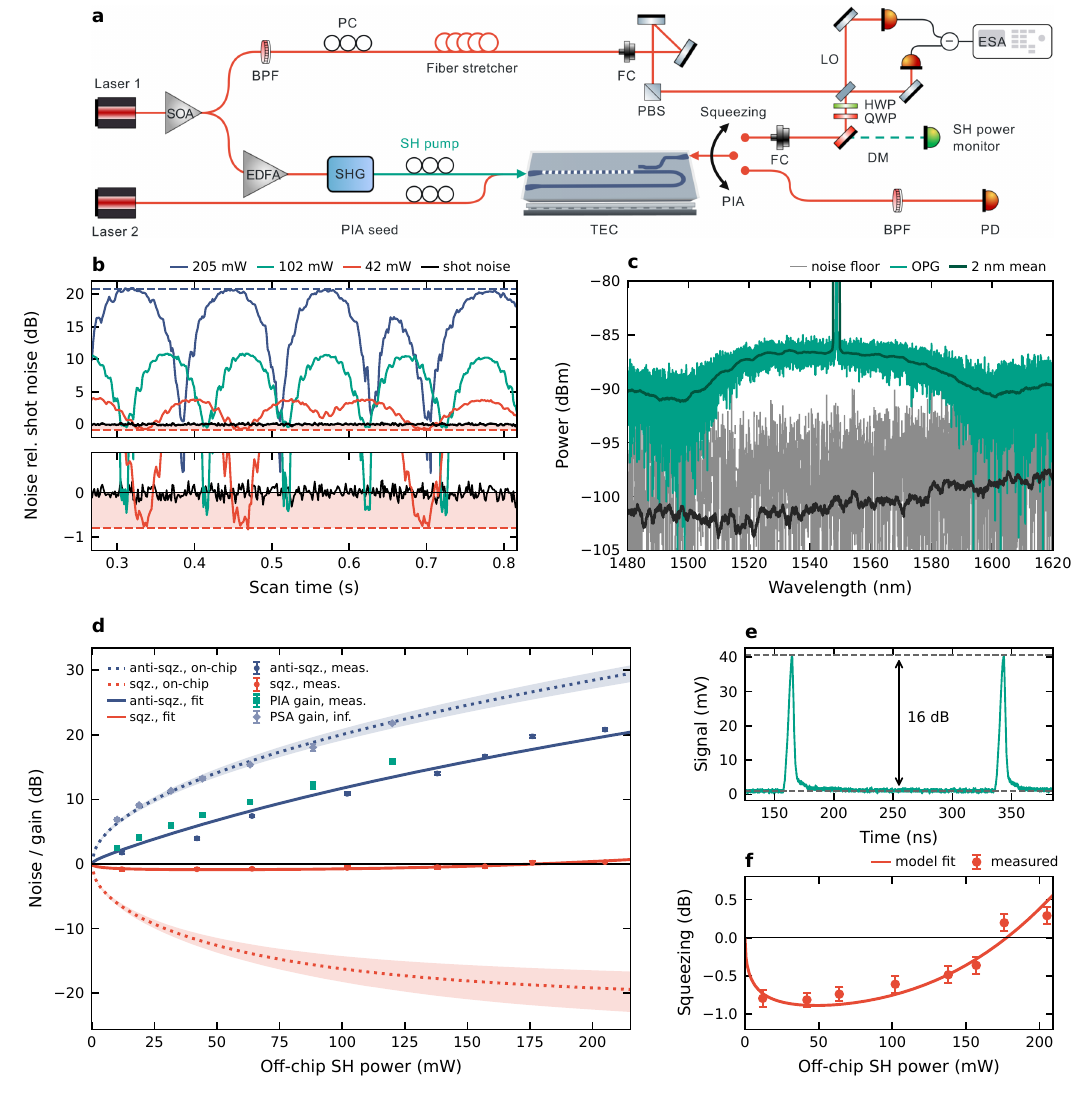}
\caption{{\bf Squeezing and gain measurements.} {\bf a}, Measurement setup.
A gated CW laser is split into a filtered local-oscillator arm and a pump arm that is amplified and frequency-doubled; the pulsed SH pump drives the TFLN OPA, and an on-chip filter separates the residual pump. Output switch selects between the two measurements: squeezed vacuum measured by scanned-phase homodyne detection, and phase-insensitive amplification of a weak detuned seed co-injected with the pump.
{\bf b}, Representative homodyne phase scans at three pump powers, relative to shot noise.
Dashed lines mark the $+20.8$~dB of anti-squeezing extracted at \SI{205}{mW} and the largest measured squeezing of $-0.8$~dB, with the band between shot noise and the largest squeezing shaded.
The lower panel expands the same traces around shot noise.
The phase scans at all eight pump powers are shown in Supplementary Section~S1.
{\bf c}, Optical parametric generation (OPG) spectrum with the pump on (green) and the detection noise floor (grey). The fluorescence pedestal has a full width at half maximum of about \SI{80}{nm}, corresponding to a phase-matching bandwidth of about \SI{10}{THz}, and the narrow feature is the response of the optical spectrum analyzer to the SH pump.
Dark lines are running means of each trace over \SI{2}{nm}, taken in linear power.
{\bf d}, Measured squeezing, anti-squeezing, PIA gain, and estimated phase-sensitive gain versus pump power, with the model fit (solid), the inferred on-chip levels (dotted, 95\% bands), and 95\% error bars.
{\bf e}, Transmitted seed at the highest PIA pump power, showing \SI{16}{dB} of gain.
{\bf f}, Expanded view of the measured squeezing, with the model fit and $1\sigma$ error bars. BPF: Bandpass filter; PC: Polarization Controller; DM: Dichroic Mirror. }
\label{fig:squeezing}
\end{figure}

We characterize quasi-CW-pumped OPA performance through parametric-gain and squeezing measurements performed with an off-chip homodyne detector.  Figure~\ref{fig:squeezing}(a) displays the experimental setup. A gated \SI{1550}{nm} laser generates \SI{8}{ns} pulses at a repetition rate of \SI{5.6}{MHz}. The output is divided into two paths: one is amplified and frequency-doubled to produce the SH pump to drive the OPA, whereas the other provides a synchronized pulsed local oscillator for homodyne detection. We record the quadrature noise at an analysis sideband of \SI{31.7}{MHz} while scanning the local-oscillator phase.

Figure~\ref{fig:squeezing}b presents representative phase scans of the quadrature noise, measured at several off-chip average SH pump powers. As expected, anti-squeezing increases monotonically with pump power, reaching $+20.8$~dB at the highest pump power of \SI{205}{mW} (Fig.~\ref{fig:squeezing}b,d), while the squeezing initially reaches a minimum of $-0.8$~dB before turning over at higher powers.
Since the LO phase is not actively stabilized, phase fluctuations mix the growing anti-squeezed quadrature into the squeezed quadrature, progressively degrading the observed squeezing, as highlighted in Fig.~\ref{fig:squeezing}f.
With the input seed removed, the optical-parametric-generation spectrum in Fig.~\ref{fig:squeezing}c spans approximately \SI{10}{THz} (about \SI{80}{nm}), confirming the ultrabroadband parametric bandwidth and its suitability for frequency- and time-multiplexed architectures.

We next perform phase-insensitive amplification (PIA) measurements, which validate the device's nonlinear performance while avoiding phase-noise contamination in squeezing and phase-sensitive amplification measurements. We inject a weak continuous-wave seed, detuned from degeneracy, together with the pulsed pump. We band-pass filter the amplified seed to reject the pump and parametric fluorescence before detection on a photodiode (Fig.~\ref{fig:squeezing}e and Supplementary Section~S3).
At the highest PIA pump power, the seed is amplified by \SI{16}{dB} at the pulse center, providing direct evidence in the time-domain of the high gain essential for all-optical feedforward operations and ultrafast loss-tolerant measurements.

The measured gain converts to a squeezing parameter through $G_\mathrm{PIA} = \cosh^2 r$, placing the classical PIA measurement on a common scale with the homodyne fit. Measured per pulse at seven pump powers, the two agree within error despite sharing no calibration, independently validating estimated phase-sensitive gain (Fig.~\ref{fig:squeezing}(d,e) and Supplementary Section~S3).
The noise figure (NF), which quantifies the degradation in signal-to-noise ratio introduced by amplification, depends fundamentally on the operating regime.
Phase-insensitive amplification, as used for the gain measurement above, is subject to the \SI{3}{dB} quantum limit~\cite{caves1982}.
Phase-sensitive amplification (PSA) of the selected quadrature, as in squeezing generation, is not subject to this limit.
A coherently amplified quadrature grows in power by the net phase-sensitive gain $G$ while the output variance rises to $G + \epsilon(G-1)$, with $\epsilon$ the excess noise introduced by the distributed propagation loss. Consequently, the NF is defined as (Supplementary Section~S2)
\begin{equation}
\mathrm{NF} = 1 + \epsilon\left(1 - \frac{1}{G}\right).
\label{eq:nfmain}
\end{equation}
Evaluated at the highest phase-sensitive gain estimated from the power dependence of the measured anti-squeezing and squeezing (Fig.~\ref{fig:squeezing}d), we obtained the NF = \SI{0.05}{dB} for a propagation loss of \SI{0.21}{dB/cm}, improving from \SI{0.30}{dB} at vanishing gain because the gain amplifies the signal above the vacuum noise introduced by the loss. The high gain and low noise figure of our OPAs support their use for strong squeezing and all-optical feedforward. Next, we rigorously characterize the relevant losses and noise contributions to estimate the squeezing accessible from our devices.

Our model incorporates parametric gain, temporal pulse overlap, optical and detection losses, and phase noise within a unified framework (Methods). Importantly, the model is strongly constrained by independent measurements rather than by the measured squeezing and anti-squeezing data alone. We treat only the squeezing rate and residual phase noise as free parameters; all other quantities, including coupling and detection losses, propagation loss, and temporal-mode parameters, are independently measured and fixed in the fit. The complete model and its derivation are provided in Supplementary Sections~S1 and~S2.

We fix the total off-chip detection efficiency at $\eta_{\mathrm{ext}}=0.219$, based on an independently determined itemized loss budget. The dominant contribution is the \SI{5.76}{dB} output-facet loss, which we resolve independently using bidirectional nonlinear characterization of the waveguide~\cite{tripathi2026,bullock2026cleo} (Supplementary Section~S6). However, propagation loss within the nonlinear interaction cannot be treated as an equivalent lumped loss after the squeezer. We therefore incorporate a waveguide propagation loss of \SI{0.21}{dB/cm} directly into a distributed gain-loss propagation model, as in Ref.~\cite{hirota2026}, whose devices are nominally identical in waveguide geometry and fabrication (Supplementary Section~S6). This distinction becomes particularly important at large parametric gain: vacuum fluctuations coupled into the waveguide near its input experience nearly the full remaining nonlinear interaction, whereas vacuum introduced near the output experiences substantially less gain. Moreover, we treat the pulsed nature explicitly by propagating the instantaneous parametric interaction across the temporal pump envelope and accounting for the overlap characterized through homodyne visibility between the squeezed field and the pulsed local oscillator.

With these independently constrained parameters, a global fit to the pump power dependent squeezing and anti-squeezing traces determines the underlying nonlinear interaction. Figure~\ref{fig:squeezing}d shows the measured squeezing (red) and anti-squeezing (blue) versus off-chip SH pump power together with the fitted model (solid curves). At the maximum pump power, the model yields a peak phase-sensitive parametric gain of $+29.0$~dB, with confidence intervals (CI) from a Monte Carlo simulation that refits the model at every trial. The fitted gain coefficient corresponds to a normalized SHG efficiency of \SI{1510}{\percent\per\watt} for an SH input-facet loss of \SI{8.2}{dB}, comparable to the \SI{1850}{\percent\per\watt} measured by second-harmonic generation on a longer, \SI{2.1}{cm} sidewall-poled waveguide fabricated with the same process~\cite{tripathi2026} (Supplementary Section~S1). Correcting for the independently measured detection efficiency, the same fit infers $-19.3$~dB of on-chip squeezing (95\% CI $[-22.6, -16.5]$~dB) and $+28.8$~dB of anti-squeezing ($[+27.5, +30.0]$~dB). It should be noted that the inferred state retains the propagation loss within the squeezer, and the inference and its uncertainties are detailed in the Methods and Supplementary Sections~S1 and S2. The fitted phase noise of \SI{59.4}{mrad} agrees with an independent pulsed local-oscillator (LO) interferometric measurement of \SI{53}{mrad} (Supplementary Section~S5).

\subsection*{TFLN Integrated Photodetectors Performance: Quantum Efficiency and Bandwidth}
\begin{figure}[!tb]
\centering
\includegraphics[width=\linewidth]{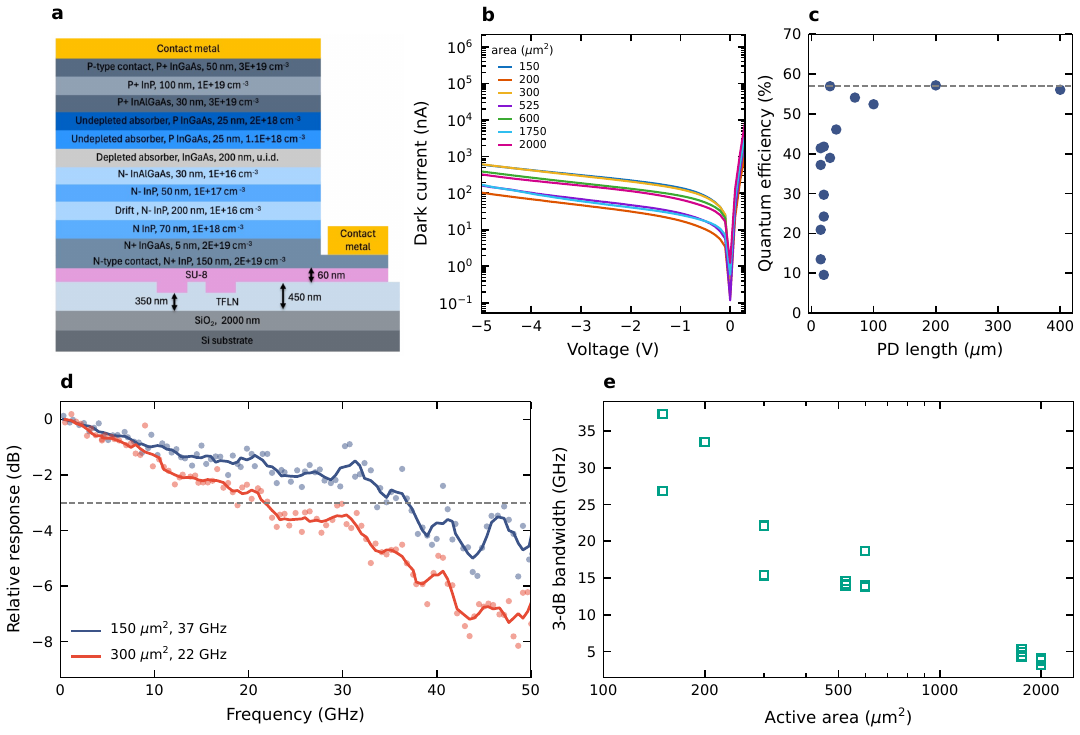}
\caption{{\bf Integrated photodiodes on TFLN.}
{\bf a}, Schematic of MUTC PD on the TFLN waveguide.
{\bf b}, Measured dark current versus bias for PD active areas from 150 to \SI{2000}{\micro m^2}.
{\bf c}, Quantum efficiency versus photodiode length at \SI{1550}{nm}, corrected for the \SI{5.16}{dB} fiber-chip coupling, saturating at $57\%$ (dashed).
{\bf d}, Relative frequency responses at \SI{0.5}{mA} and \SI{-5}{V} for 150 and \SI{300}{\micro m^2} devices (points: data, lines: moving average), with 3-dB bandwidths of 37 and \SI{22}{GHz}.
{\bf e}, 3-dB bandwidth versus PD active area, consistent with a resistance-capacitance limit. }
\label{fig:detector}
\end{figure}

Although quantum-state generation, all-optical feedforward, and preamplification are performed optically, practical operation still requires high-bandwidth photodetectors for homodyne measurements in MBQC. Integrating photodetectors and low-loss interferometers directly with the TFLN circuit minimizes intermediate coupling losses while reducing the footprint and complexity. To realize this interface, we heterogeneously integrate modified uni-traveling-carrier photodiodes with a \SI{250}{nm} InGaAs absorber on TFLN waveguides by adhesive bonding, with the \SI{60}{nm} SU-8 interlayer thin enough for efficient evanescent coupling from the waveguide into the absorber (Fig.~\ref{fig:detector}a)~\cite{guo2022}.
Dark currents reach as low as \SI{100}{nA} at \SI{-5}{V} across PD active areas from 150 to \SI{2000}{\micro m^2} (Fig.~\ref{fig:detector}b).
Edge-coupling \SI{1550}{nm} light through a lensed fiber and correcting the input power by the independently measured \SI{5.16}{dB} fiber-chip coupling loss, the quantum efficiency rises with photodiode length and reaches $57\%$ (\SI{0.71}{A/W}) for a $20\times\SI{30}{\micro m^2}$ device (Fig.~\ref{fig:detector}(c)). The QE saturates around this value for even longer PDs, which we attribute to optical losses in the p-type InGaAs contact layer and top contact metal. Note that the current QE estimates are conservative because we cannot accurately estimate on-chip power from linear transmission measurements alone if the coupling efficiencies are asymmetrical~\cite{tripathi2026, chen2026universal, wu2026breaking}.

Figure~\ref{fig:detector}d shows measured frequency responses using an optical heterodyne setup. For PDs with areas of \SI{150}{\micro m^2} and \SI{300}{\micro m^2}, we found 3 dB bandwidths of 37 GHz and 22 GHz, respectively.  Figure~\ref{fig:detector}e summarizes our bandwidth results, indicating that PDs are limited by the resistance-capacitance (RC) time limit.
To further improve QE, we will replace the absorbing InGaAs P-contact layer with a quaternary material with a larger bandgap and optimize the top metal contact~\cite{Westcott2026HeterogeneousPhotodiodes}. We expect that reducing junction capacitance by reducing the area will further improve the bandwidth, comfortably covering the sideband frequencies, lock tones, and ultrafast quadrature measurements. We carry the efficiency in the gate analysis below as the available integrated homodyne efficiency $\eta_\mathrm{hd} = 0.57$.

\subsection*{Towards All-optical Quantum Teleportation for Ultrafast Computation}

\begin{figure}[!t]
\centering
\includegraphics[width=0.9\linewidth]{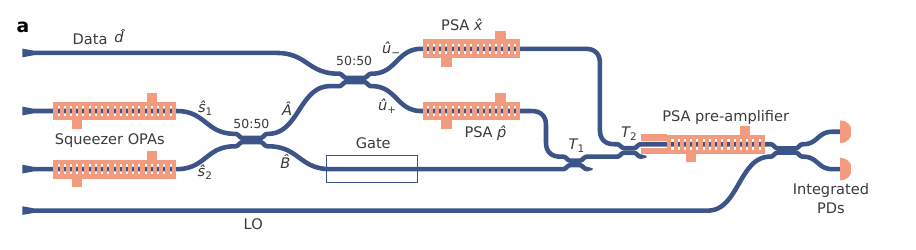}\\[6pt]
\includegraphics[width=\linewidth]{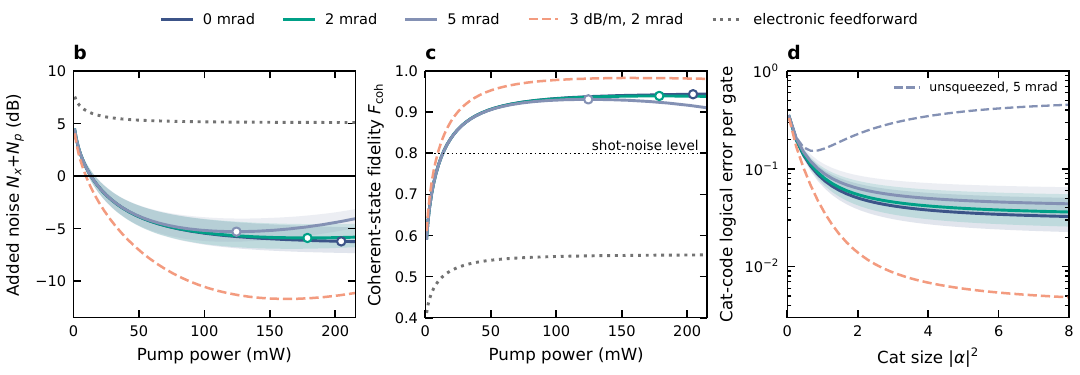}
\caption{{\bf The all-optical teleportation gate and its projected performance.} {\bf a}, Simplified chip layout of the gate drawn with the components of this work, waveguides in blue, poling and electro-optic contacts in orange, pump paths omitted.
Symbols mark the modes and beam splitter transmissions of Supplementary Section~S4.
The data mode enters top left. The outlined box marks the slot for an offline gate $\hat U(\hat x)$, left empty in the projection.
The output passes the phase shifter and the PSA pre-amplifier to the on-chip homodyne, with the LO entering along the bottom rail.
{\bf b}, Total added noise $N_x + N_p$ versus pump power at residual phase noise of 0, 2, and \SI{5}{mrad}, with circles at the optima and 95\% Monte-Carlo bands.
The gray dotted curve uses electronic feedforward from the integrated detectors without pre-amplification ($\eta_\mathrm{hd} = 0.57$, zero phase noise), and the orange dashed curve is the last row of Table~\ref{tab:gate}.
Curves above \SI{205}{mW} extrapolate the fitted gain beyond the measured range.
{\bf c}, Teleported coherent-state fidelity for the same cases, with the dotted line marking $N_x + N_p$ equal to the shot-noise level.
{\bf d}, Logical error rate per gate of the squeezed-cat qubit with optimized squeezing versus cat size at each optimum, and of the unsqueezed cat at \SI{5}{mrad} (purple dashed).}
\label{fig:gate}
\end{figure}

Broadband squeezing, high-gain parametric amplification, and broadband photodetection are the hardware needed for MBQC at ultrafast clock rates.
To evaluate the demonstrated OPAs and photodiodes, we model an all-optical teleportation gate built from them~\cite{ralph1999,yamashima2025} (Fig.~\ref{fig:gate}a).
Two squeezer OPAs interfere on a 50:50 beam splitter to form an Einstein--Podolsky--Rosen (EPR) state, and one EPR mode meets the data mode on a second 50:50 beam splitter for the Bell measurement.
Instead of being measured and fed forward electronically~\cite{furusawa1998}, the two Bell outputs enter high-gain phase-sensitive OPAs, identical to the squeezers, which amplify orthogonal quadratures to macroscopic amplitudes~\cite{ralph1999,chen2020}.
Two directional couplers act as displacement beam splitters, injecting the amplified fields into the remaining EPR arm to implement the feedforward displacements required for unity-gain teleportation, with a combined power transmission of $99.5\%$.
No element of the loop is electronic, so the teleportation bandwidth is the optical bandwidth of the OPAs.
All-optical feedforward has been demonstrated at \SI{28.4}{dB} gain and \SI{1.3}{THz} bandwidth with dry-etched PPLN ridge waveguide OPAs~\cite{yamashima2025} with an estimated mode area of about \SI{23}{\micro m^2} at \SI{1550}{nm}, and all-optical teleportation of coherent wavepackets has been reported over \SI{1}{THz} at a fidelity of $0.77$~\cite{suzuki2026}.
The nanophotonic OPAs characterized here, with a mode area of \SI{0.9}{\micro m^2}, reach an inferred peak gain of \SI{29.0}{dB} over \SI{10}{THz} (Fig.~\ref{fig:squeezing}c).
Dispersion engineering of the waveguide cross-section can further extend this bandwidth~\cite {jankowski2020,nehra2022,ledezma2022}.

The outlined slot in Fig.~\ref{fig:gate}a marks where gate teleportation would apply an offline gate $\hat U(\hat x)$ to the resource~\cite{gottesman1999,bartlett2003}. In general, gate teleportation requires feedforward corrections that depend on both $\hat U$ and the Bell measurement outcomes~\cite{bartlett2003,alexander2018}. We therefore evaluate the circuit with this region left empty ($\hat U=\hat I$), where fixed displacement beam splitters implement the required corrections.
We measure the output using PSA-assisted homodyne detection~\cite{li2020}.
A PSA amplifies the quadrature selected by a phase shifter by its net gain \SI{28.7}{dB} before detection~\cite{nehra2022,inoue202243,shaked2018,kalash2023,williams2025,kawasaki2024}, which divides the detector inefficiency by the gain and gives an effective detection efficiency of $98\%$ from the $57\%$ detector demonstrated in this work.
The largest squeezing this detection can measure is then $-16.4$~dB, compared with $-3.6$~dB without pre-amplification. Remarkably, this limit changes by less than \SI{0.3}{dB} for any photodiode efficiency between $0.4$ and $0.7$, thanks to the PSA's high gain and low propagation loss (Supplementary Section~S4).

\begin{table}[!t]
\centering
\caption{Projected gate performance at residual phase noise of 0, 2, and \SI{5}{mrad}, each at its optimal pump power, with 95\% confidence intervals in brackets.
The gain is the peak phase-sensitive gain at $P_\mathrm{opt}$, $N_x{+}N_p$ the total added noise relative to the shot-noise level, $F_\mathrm{coh}$ the teleported coherent-state fidelity, $F_\mathrm{cat}$ the even-cat fidelity at $|\alpha|^2 = 2$, $p_L$ the logical error rate per gate (summed bit-flip and phase-flip probability) of the squeezed-cat code with optimized squeezing, and $N$ the number of sequential gates before the accumulated noise $N_x + N_p$ reaches the shot-noise level.
The last row projects the same gate with \SI{3}{dB/m} propagation loss and \SI{0.01}{dB} interconnect loss per path, at \SI{2}{mrad} residual phase noise (central values)}

\label{tab:gate}
\small
\setlength{\tabcolsep}{2.4pt}
\begin{tabular}{lccccccc}
\toprule
scenario & $P_\mathrm{opt}$ (mW) & gain (dB) & $N_x{+}N_p$ (dB) [95\%] &
$F_\mathrm{coh}$ [95\%] & $F_\mathrm{cat}$ & $p_L$ & $N$\\
\midrule
$\sigma_\phi = 0$ & 205 & 29.0 & $-6.2\ [-7.3, -4.9]$ &
$0.944\ [0.924, 0.956]$ & 0.78 & $5.0\times 10^{-2}$ & 4.2\\
\SI{2}{mrad} & 179 $[161, 199]$ & 27.2 & $-5.9\ [-6.9, -4.6]$ &
$0.940\ [0.920, 0.952]$ & 0.77 & $5.5\times 10^{-2}$ & 3.9\\
\SI{5}{mrad} & 125 $[113, 138]$ & 22.6 & $-5.3\ [-6.3, -4.1]$ &
$0.931\ [0.910, 0.944]$ & 0.74 & $6.3\times 10^{-2}$ & 3.4\\
\midrule
\SI{3}{dB/m}, \SI{2}{mrad} & 163 & 25.9 & $-11.7$ & $0.983$ & 0.92 & $1.4\times 10^{-2}$ & 14.8\\
\bottomrule
\end{tabular}
\end{table}

We propagate the measured squeezing, gain, propagation loss, and detection efficiency through a component-level noise model of the circuit (Supplementary Section~S4), assuming a loss of \SI{0.05}{dB} per passive path and coupling.
We attribute the phase noise of about \SI{60}{mrad} in our measurement to the semiconductor optical amplifier that gates the pulses rather than to the squeezer, so the model uses instead the residual phase noise of on-chip locks, 0, 2, or \SI{5}{mrad} on every locked phase.
Integrated interferometers have already achieved phase noise below \SI{0.4}{mrad} rms between \SI{100}{kHz} and \SI{10}{MHz} even without active stabilization~\cite{thiel2026}.
The model describes a data mode at the center of the pump pulse, and pump powers are averages over the \SI{5.6}{MHz} pulse train.
Referred to the input through the overall signal transmission of $0.972$, the gate adds Gaussian noise that is equal and uncorrelated in the two quadratures.
At full pump without residual phase noise, this added noise is $N_q = 0.119$ times the shot-noise level per quadrature ($-9.2$~dB), and the teleported coherent-state fidelity $F_\mathrm{coh} = 1/(1 + N_q/2)$ is $0.944$ (Table~\ref{tab:gate}).

This exceeds the classical limit of $1/2$~\cite{braunstein2000}, the no-cloning limit of $2/3$~\cite{grosshans2001}, the highest deterministic coherent-state teleportation fidelity reported to date, $0.83$~\cite{yukawa2008}, and the $0.92$ reached probabilistically with noiseless linear amplification~\cite{zhao2023}.
An even cat state with $|\alpha|^2 = 2$ is teleported with a fidelity of $0.78$.
We estimate the logical error probability of the squeezed-cat encoding from the combined probabilities of displacement-induced bit and phase errors, $p_L = \min_\lambda (p_X + p_Z)$, optimizing the codeword squeezing $\lambda$ at each cat size (Supplementary Section~S4).
This gives $p_L = 5.0\times 10^{-2}$ per gate, and $6.3\times 10^{-2}$ at \SI{5}{mrad}, compared with $0.23$ for the unsqueezed cat (Fig.~\ref{fig:gate}d).
Residual phase noise of 2 and \SI{5}{mrad} lowers the optimal pump power to \SI{179}{mW} and \SI{125}{mW} and the fidelity only to $0.940$ and $0.931$ (Fig.~\ref{fig:gate}b,c).

The amplifiers also make the integrated photodiodes usable in this circuit.
Measuring the Bell outputs directly on the photodiodes and performing the electronic feedforward would add $2(1-\eta_m)/\eta_m = 1.55$ times the shot-noise level per quadrature, at the detection efficiency $\eta_m = 0.56$, the photodiode quantum efficiency $\eta_\mathrm{hd} = 0.57$ after the assumed \SI{0.05}{dB} interconnect loss of the path to the photodiode.
This is more than ten times the noise of the optical circuit and lowers the fidelity to $0.55$ (dotted curves in Fig.~\ref{fig:gate}b,c), and matching the all-optical gate this way would require a detection efficiency above $0.98$.

To first order, the resource and the feedforward amplifiers add $0.046$ and $0.045$ to $N_q$ and the input and output paths add $0.023$ (Supplementary Section~S4).
Propagation loss accounts for $0.046$ of the total and the assumed \SI{0.05}{dB} interconnect losses for $0.069$, so both limit the gate.
At \SI{2}{mrad}, reducing the propagation loss to \SI{3}{dB/m}, close to the \SI{2.7}{dB/m} demonstrated in thin-film lithium niobate waveguides~\cite{zhang2017optica}, raises the fidelity from $0.940$ to $0.957$, and reducing instead the interconnect losses to \SI{0.01}{dB} per path raises it to $0.965$.
With both reductions the same circuit reaches $F_\mathrm{coh} = 0.983$, a cat fidelity of $0.92$, and 15 sequential gates before the accumulated noise $N_x + N_p$ reaches the shot-noise level (last row of Table~\ref{tab:gate} and orange dashed curves in Fig.~\ref{fig:gate}b--d).

\FloatBarrier
\section*{Conclusions}

We have demonstrated the nonlinear, routing, and detection building blocks of an all-optical continuous-variable architecture on TFLN.
A sidewall-poled traveling-wave OPA with an on-chip pump filter shows a parametric bandwidth of about \SI{10}{THz}, and off-chip homodyne detection measures $-0.8$~dB of squeezing and $+20.8$~dB of anti-squeezing.
With the facet loss, propagation loss, and phase noise measured independently, the model infers a peak phase-sensitive gain of $+29.0$~dB and an amplifier noise figure of \SI{0.05}{dB}, and phase-insensitive gain measurements confirm the gain calibration.
Heterogeneously integrated MUTC photodiodes reach a quantum efficiency of $57\%$ and a 3-dB bandwidth of \SI{37}{GHz}.
Propagated through a component-level noise model, these parameters project an all-optical teleportation gate with a coherent-state fidelity of $0.94$ and an even-cat fidelity of $0.78$, and PSA-assisted homodyne detection raises the effective efficiency of the photodiodes from $57\%$ to $98\%$. Our results have three implications for an all-optical teleportation architecture in TFLN platform.
\begin{itemize}
    \item \textit{First}, the architecture is feasible near term and admits a natural experimental progression.
The nearest experiment is the PSA-assisted homodyne detection itself: a squeezer OPA, a PSA pre-amplifier, and an integrated detector. The projection yields a measured squeezing approaching \SI{15}{dB}, with no components beyond those characterized in this work. In the proposed teleportation circuit, the amplified Bell quadratures drive the feedforward displacements directly, leaving photodetection to the final readout.
Propagation and interconnect losses then dominate the added noise.
At full pump power, assuming negligible residual phase noise and $0.05~\mathrm{dB}$ of loss per passive path and coupling, the input-referred unity-gain model predicts teleportation fidelities of $0.94$ for coherent states and $0.78$ for cat states with $|\alpha|^2=2$. The tolerances are tight. Critically, the two arms of the EPR state must be matched within \SI{0.04}{dB} in transmission, and the amplitude gain of each feedforward path must be held to within $5\times 10^{-3}$ of its design value, which requires the amplifier pump power to be stable to $0.31\%$.
These relax to \SI{0.09}{dB}, $1.1\times 10^{-2}$, and $0.6\%$ at the optimal pump power for \SI{5}{mrad} of phase noise (Supplementary Section~S4).

\item \textit{Second}, optical loss emerges as the principal limitation
to the projected teleportation performance. Expressed as
an equivalent squeezing $S_{\mathrm{eq}}=-10\log_{10}N_q$,
the added noise corresponds to \SIrange{8.3}{9.2}{dB}
per quadrature across the range of residual phase noise
considered here. At \SI{2}{mrad}, eliminating phase
noise entirely improves the equivalent squeezing by only
\SI{0.3}{dB}. Reducing the propagation loss to
\SI{3}{dB/m} and the interconnect loss to \SI{0.01}{dB}
per path suppresses the added noise nearly fourfold,
raising the equivalent squeezing from \SI{8.9}{dB}
to \SI{14.7}{dB} (Table~\ref{tab:gate}). Such a
reduction would substantially relax the noise budget
for analog quantum error correction  with
Gottesman--Kitaev--Preskill qubits~\cite{gkp2001,fukui2018}.

\item \textit{Third}, our results highlight the importance of where photodetection occurs in the quantum circuit. Without preamplification, the integrated photodiodes would dominate the teleportation noise and limit the observable squeezing to \SI{3.6}{dB} below shot noise. Optical feedforward confines photodetection to the final readout, where phase-sensitive preamplification suppresses the contribution of detector inefficiency by nearly three orders of magnitude, raising the projected effective detection efficiency from $57\%$ to $98\%$. The remaining measurement noise is governed primarily by coupling and propagation losses in the preamplifier. The resulting tolerance to downstream optical loss enables modular integration, in which nonlinear quantum circuits and photodetectors are fabricated on separate chips and then interconnected through photonic wire bonding. This approach would allow each platform to be independently optimized for its material and fabrication requirements, accelerating the development of heterogeneous quantum photonic systems.

\end{itemize}

Integrating a pulsed squeezer, a phase-sensitive preamplifier, and a balanced receiver on a single TFLN chip would provide a direct experimental test of the predicted performance. Beyond readout, our results open a path towards ultrafast processors in which light carries both quantum information and feedforward signals in MBQC architectures.

\section*{Methods}

\subsection*{Device fabrication}

\subsubsection*{Squeezer circuit}
We fabricate the squeezer chip on a 500-nm-thick MgO-doped x-cut TFLN wafer.
We pattern near-single-mode ridge waveguides with a top width of approximately \SI{1.5}{\micro m}, an etch depth of approximately \SI{200}{nm}, and a sidewall angle of approximately $65^\circ$ by 100-kV electron-beam lithography with an HSQ hard mask, dry etch them, and clad them with a conformal 100-nm PECVD SiO$_2$ layer.
The fundamental TE mode of this cross section has a mode area of \SI{0.92}{\micro m^2} at \SI{1550}{nm}.
We pole the etched waveguides using sidewall electrodes deposited on a conformal oxide layer. The selected poling periods quasi-phase-match the desired fundamental-TE interaction while leaving parasitic TE--TM processes strongly phase-mismatched~\cite{beaudoin2025towards, houde2025ultrashort}. Suppressing these intermodal processes is essential because they can generate two-mode squeezing that degrades the squeezing measured with a local oscillator matched only to the fundamental TE mode. In addition, we locally adapt the poling period to the ellipsometrically mapped film thickness to maintain phase matching along the full \SI{1.5}{cm} device.
This etch-before-sidewall-poling sequence avoids the domain-dependent differential-etching loss associated with pre-poled films. The complete fabrication process and the classical nonlinear characterization methods of the platform are discussed in the companion manuscript~\cite{tripathi2026}.

\subsubsection*{Integrated photodetectors}
The photodetectors were fabricated on a
\SI{500}{\nano\metre}-thick MgO-doped X-cut thin-film lithium niobate
(TFLN) wafer (NanoLN). The waveguides were designed with a top width
of approximately \SI{1.3}{\micro\metre}, an etch depth of
\SI{100}{\nano\metre}, and a sidewall angle of approximately
\ang{65}. To provide a planar bonding surface for the subsequent
integration of photodetectors through an SU-8 adhesive layer, the
waveguides were defined using a trench-based geometry rather than
conventional ridge structures. In this configuration, only the
regions adjacent to the waveguide cores were etched, preserving
the surrounding TFLN surface for detector bonding. Waveguide patterns were defined by \SI{50}{\kilo\volt}
electron-beam lithography (Raith) using a positive-tone ZEP520A
resist at an exposure dose of \SI{160}{\micro\coulomb\per\centi\metre\squared}.
The trench patterns were exposed using a double-pass
bulk-and-sleeve writing strategy. A low-current sleeve exposure
defined the trench boundaries with high spatial resolution,
whereas a higher-current bulk exposure cleared the interior
regions, reducing the total writing time while preserving
edge definition. Following exposure, the resist was developed
in o-xylene at room temperature for \SI{75}{\second}. The patterns were transferred into TFLN using argon-based
inductively coupled plasma reactive-ion etching (ICP-RIE;
Oxford PlasmaPro 1000), with an optimized etch rate of
approximately \SI{22}{\nano\metre\per\minute}.
Residual ZEP520A was removed using hot
N-methyl-2-pyrrolidone (NMP) at \SI{120}{\celsius}.
The samples were subsequently cleaned in an RCA-1 solution
maintained at \SIrange{55}{60}{\celsius} to remove
etch-induced redeposition and residual contaminants.
The resulting etch depth was measured to be
\SI{100}{\nano\metre} using stylus profilometry (Dektak).

The III-V epitaxial layers were grown as a p-down structure on a semi-insulating InP substrate, with a total absorber thickness of \SI{250}{nm} including both depleted and undepleted layers~\cite{guo2022}.
The PD die was bonded onto the TFLN waveguide chip using SU-8 as the adhesive at \SI{140}{\celsius} with a \SI{300}{N} force for 1.5 hours.
The SU-8 thickness was estimated to be \SI{60}{nm}, which is sufficiently thin to enable efficient evanescent coupling from the waveguide to the photodetector.
Before bonding, the PD die was mechanically thinned from \SI{640}{\micro m} to \SI{220}{\micro m} to reduce wet-etching time during InP substrate removal.
The remaining InP substrate was removed in about 30 minutes using a 3:1 HCl:H$_2$O solution, with the edges of the PD die protected with photoresist to avoid lateral etching.
To form P-metal contacts, we deposited Ti (\SI{20}{nm})/Pt (\SI{30}{nm})/Au (\SI{80}{nm})/Pd (\SI{90}{nm}) followed by lift-off.
Pd served as a hard mask for self-aligned dry etching using inductively coupled plasma-reactive ion etching to form the P-mesa.
This technique helps avoid potential misalignment between the P-contact metal and the P-mesa.
Next, we deposited the N-contact metal stack, AuGe (\SI{30}{nm})/Au (\SI{80}{nm}), and, after lift-off, wet-etched the n-mesa to form the double-mesa PD.
For airbridge fabrication, we used a double-layer photoresist, a Ti (\SI{10}{nm})/Au (\SI{80}{nm}) metal seed layer, and Au electroplating with a thickness of \SI{2}{\micro m}.

\subsection*{Squeezing measurement} We gate a continuous-wave \SI{1550}{nm} laser with a semiconductor optical amplifier into pulses of approximately \SI{8}{ns} at \SI{5.595}{MHz} and split it into two paths.
We amplify and frequency double the first path in a fiber-coupled module to produce the pulsed SH pump, which we couple onto the chip into the poled section.
An on-chip pump filter separates the residual pump from the squeezed output, which we measure by balanced homodyne detection against the second, filtered path as pulsed LO.
We scan the LO phase and record the noise as zero-span traces at a \SI{31.7}{MHz} sideband, between adjacent harmonics of the repetition rate, with an LO-only shot-noise reference and \SI{13.0(1)}{dB} of shot-noise clearance.
We extract the squeezing and anti-squeezing levels at each of eight pump powers between 12 and \SI{205}{mW} from five phase scans per power, keeping the scan with the deepest squeezing, since the alignment was optimized during the acquisition (Supplementary Section~S1).

\subsection*{Model and inference} The fit takes as input the sixteen measured noise levels, squeezing and anti-squeezing at each of the eight pump powers, and returns two numbers: the parametric gain coefficient per unit pump energy $g_\mathrm{eff}$ and the rms phase noise $\sigma_\phi$.
Every other input is measured separately and held fixed.
Because the parametric gain follows the instantaneous pump power, the squeezing varies across the pump pulse, and the model builds the time-dependent squeezing parameter from the pump pulse recorded on a photodiode, with the slow tail of the detector response truncated.
The homodyne detector measures the whole pulse at once, weighted by the instantaneous LO power, so the model averages the time-dependent squeezing and anti-squeezing over the LO envelope, recorded and truncated in the same way.
Parametric gain and propagation loss act together along the waveguide.
For a vacuum input, this distributed gain--loss model gives the anti-squeezed and squeezed variances at the waveguide output, normalized to vacuum noise, as~\cite{beaudoin2025towards}
\begin{align}
V_+^\mathrm{on} &= \frac{2r}{2r-a}e^{2r-a} - \frac{a}{2r-a},
\label{eq:Vantimain}\\
V_-^\mathrm{on} &= \frac{a}{2r+a}
   + \Bigl(1-\frac{a}{2r+a}\Bigr)e^{-(2r+a)},
\label{eq:Vsqzmain}
\end{align}
where $r$ is the time-dependent squeezing parameter and $a =\alpha L\ln 10/10$ is the total propagation loss in nepers for a loss $\alpha$ in dB/cm over the waveguide length $L = \SI{1.5}{cm}$.
In the lossless limit they reduce to $e^{\pm 2r}$.
We fix $\alpha$ at the midpoint loss of \SI{0.21}{dB/cm} (Supplementary Section~S6) in the fit and use the same model for the on-chip inference below.
Averaging $V_\pm^\mathrm{on}$ over the LO envelope $s_\mathrm{FH}(t)$, normalized to unit area, gives
\begin{align}
\mathcal I_\pm(P) = \int s_\mathrm{FH}(t)\, V_\pm^\mathrm{on}\bigl(r(t), a\bigr)\dd t,
\label{eq:integralsmain}
\end{align}
where $P$ is the off-chip average SH pump power.
Phase noise between the signal and LO paths mixes a fraction $\sigma_\phi^2$ of the large anti-squeezing into the measured squeezing, so the measured squeezing reaches an optimum and then degrades at higher pump power.
All losses after the waveguide compose into a single fixed beam splitter of transmission $\eta = 0.219$. These are the output facet from the bidirectional measurement, the squared homodyne visibility, the detector efficiency, and the shot-noise clearance.
The model for the measured anti-squeezing and squeezing is
\begin{align}
V_\mathrm{anti}(P) &= \eta\bigl[(1-\sigma_\phi^2)\mathcal I_+(P)
                     + \sigma_\phi^2\mathcal I_-(P)\bigr] + (1-\eta),
\label{eq:fitmain}\\
V_\mathrm{sqz}(P)  &= \eta\bigl[(1-\sigma_\phi^2)\mathcal I_-(P)
                     + \sigma_\phi^2\mathcal I_+(P)\bigr] + (1-\eta).
\nonumber
\end{align}
The two data sets then constrain the two parameters in complementary ways: anti-squeezing, nearly immune to loss, constrains the gain curve, while squeezing, pulled toward vacuum by loss and contaminated by phase noise, constrains $\sigma_\phi$.
The fit is a weighted least squares over all sixteen levels with fourteen degrees of freedom. A control fit with the pulse averaging removed reproduces the rise of the anti-squeezing with pump power less well, so we include the pulse shapes in the model.
We infer on-chip levels by evaluating Eqs.~\eqref{eq:Vantimain} and~\eqref{eq:Vsqzmain} at the fitted peak squeezing parameter with unit detection efficiency and zero phase noise.
We then derive all confidence intervals from a 1000-trial Monte Carlo in which every fixed input is resampled within its measured uncertainty and the fit is repeated from scratch, so the intervals inherit the correlation between the loss calibration and the fitted gain.

We discuss the complete derivations, the loss budget, and the facet-resolving characterization in detail in Supplementary Sections~S1, S2, and~S6.

\subsection*{Gate projection} We model the gate by following the quadrature operators of every mode through each component of the circuit.
Each loss acts as a beam splitter that adds vacuum noise, and each amplifier follows the distributed gain--loss model of the characterized waveguide.
We set the transmissions of the displacement beam splitters so that the teleportation gain is unity and refer the output to the input through the overall signal transmission of the circuit.
The result is the input state followed by added Gaussian noise, whose variance we obtain in closed form and check against a full numerical propagation of the covariance matrix.
Residual phase noise enters through the two squeezers and through the five interferometric phases of the teleporter, each averaged to second order in the rms phase.
All fidelities then follow from closed-form Gaussian integrals.
For the comparison with electronic feedforward, we replace the feedforward paths by homodyne measurements of efficiency $\eta_m$ whose outcomes are scaled by $\sqrt{2/\eta_m}$, so that the detector inefficiency adds $2(1-\eta_m)/\eta_m$ to each output quadrature.
We model the final PSA-assisted homodyne detection with the same amplifier model placed ahead of the detector.
The complete derivation, including the analysis of the PSA-assisted detection, the requirement bounds, and the encoded-qubit analysis, is given in Supplementary Section~S4.

\subsection*{Use of AI} During manuscript preparation, the authors used AI to assist with manuscript drafting, language refinement and the development of data-analysis code.
The authors reviewed and edited all AI-assisted text and code and take full responsibility for the analyses, interpretation of the results, and accuracy and integrity of the final manuscript.

\clearpage
\bibliographystyle{unsrtnat}
\bibliography{refs}

\begin{thebibliography}{65}
\providecommand{\natexlab}[1]{#1}
\providecommand{\url}[1]{\texttt{#1}}
\expandafter\ifx\csname urlstyle\endcsname\relax
  \providecommand{\doi}[1]{doi: #1}\else
  \providecommand{\doi}{doi: \begingroup \urlstyle{rm}\Url}\fi

\bibitem[Ralph(1999)]{ralph1999}
T.~C. Ralph.
\newblock All-optical quantum teleportation.
\newblock \emph{Opt. Lett.}, 24:\penalty0 348--350, 1999.

\bibitem[Yokoyama et~al.(2013)Yokoyama, Ukai, Armstrong, Sornphiphatphong,
  Kaji, Suzuki, Yoshikawa, Yonezawa, Menicucci, and Furusawa]{yokoyama2013}
Shota Yokoyama, Ryuji Ukai, Seiji~C. Armstrong, Chanond Sornphiphatphong,
  Toshiyuki Kaji, Shigenari Suzuki, Jun-ichi Yoshikawa, Hidehiro Yonezawa,
  Nicolas~C. Menicucci, and Akira Furusawa.
\newblock Ultra-large-scale continuous-variable cluster states multiplexed in
  the time domain.
\newblock \emph{Nature Photonics}, 7:\penalty0 982--986, 2013.
\newblock \doi{10.1038/nphoton.2013.287}.

\bibitem[Asavanant and Furusawa(2022)]{asavanant2022}
Warit Asavanant and Akira Furusawa.
\newblock \emph{Optical Quantum Computers: A Route to Practical Continuous
  Variable Quantum Information Processing}.
\newblock AIP Publishing, Melville, New York, 2022.

\bibitem[Larsen et~al.(2019)Larsen, Guo, Breum, Neergaard-Nielsen, and
  Andersen]{larsen2019}
Mikkel~V. Larsen, Xueshi Guo, Casper~R. Breum, Jonas~S. Neergaard-Nielsen, and
  Ulrik~L. Andersen.
\newblock Deterministic generation of a two-dimensional cluster state.
\newblock \emph{Science}, 366:\penalty0 369--372, 2019.

\bibitem[Madsen et~al.(2022)]{madsen2022}
Lars~S. Madsen et~al.
\newblock Quantum computational advantage with a programmable photonic
  processor.
\newblock \emph{Nature}, 606:\penalty0 75--81, 2022.

\bibitem[Roh et~al.(2025)Roh, Gwak, Yoon, and Ra]{roh2025generation}
Chan Roh, Geunhee Gwak, Young-Do Yoon, and Young-Sik Ra.
\newblock Generation of three-dimensional cluster entangled state.
\newblock \emph{Nature Photonics}, 19\penalty0 (5):\penalty0 526--532, 2025.

\bibitem[Chen et~al.(2014)Chen, Menicucci, and Pfister]{chen2014experimental}
Moran Chen, Nicolas~C Menicucci, and Olivier Pfister.
\newblock Experimental realization of multipartite entanglement of 60 modes of
  a quantum optical frequency comb.
\newblock \emph{Physical review letters}, 112\penalty0 (12):\penalty0 120505,
  2014.

\bibitem[Roslund et~al.(2014)Roslund, De~Araujo, Jiang, Fabre, and
  Treps]{roslund2014wavelength}
Jonathan Roslund, Renn{\'e}~Medeiros De~Araujo, Shifeng Jiang, Claude Fabre,
  and Nicolas Treps.
\newblock Wavelength-multiplexed quantum networks with ultrafast frequency
  combs.
\newblock \emph{Nature Photonics}, 8\penalty0 (2):\penalty0 109--112, 2014.

\bibitem[Larsen et~al.(2025)Larsen, Bourassa, Kocsis, Tasker, Chadwick,
  Gonz{\'a}lez-Arciniegas, Hastrup, Lopetegui-Gonz{\'a}lez, Miatto, Motamedi,
  Noro, Roeland, Baby, Chen, Contu, Di~Luch, Drago, Giesbrecht, Grainge,
  Krasnokutska, Menotti, Morrison, Puviraj, Rezaei~Shad, Hussain, McMahon,
  Ortmann, Collins, Ma, Phillips, Seymour, Tang, Yang, Vernon, Alexander, and
  Mahler]{larsen2025}
M.~V. Larsen, J.~E. Bourassa, S.~Kocsis, J.~F. Tasker, R.~S. Chadwick,
  C.~Gonz{\'a}lez-Arciniegas, J.~Hastrup, C.~E. Lopetegui-Gonz{\'a}lez, F.~M.
  Miatto, A.~Motamedi, R.~Noro, G.~Roeland, R.~Baby, H.~Chen, P.~Contu,
  I.~Di~Luch, C.~Drago, M.~Giesbrecht, T.~Grainge, I.~Krasnokutska, M.~Menotti,
  B.~Morrison, C.~Puviraj, K.~Rezaei~Shad, B.~Hussain, J.~McMahon, J.~E.
  Ortmann, M.~J. Collins, C.~Ma, D.~S. Phillips, M.~Seymour, Q.~Y. Tang,
  B.~Yang, Z.~Vernon, R.~N. Alexander, and D.~H. Mahler.
\newblock Integrated photonic source of {Gottesman}--{Kitaev}--{Preskill}
  qubits.
\newblock \emph{Nature}, 642:\penalty0 587--591, 2025.
\newblock \doi{10.1038/s41586-025-09044-5}.

\bibitem[Jia et~al.(2026)Jia, You, Zhai, Zhu, Zheng, Dai, Fu, Su, Gong, and
  Wang]{jia2026monolithic}
Xinyu Jia, Chang You, Chonghao Zhai, Xuezhi Zhu, Yun Zheng, Tianxiang Dai,
  Zhaorong Fu, Xiaolong Su, Qihuang Gong, and Jianwei Wang.
\newblock Monolithic integration of continuous-variable cluster-state
  generation, manipulation and measurement.
\newblock \emph{Nature Photonics}, 20\penalty0 (4):\penalty0 428--436, 2026.

\bibitem[Adcock et~al.(2019)Adcock, Vigliar, Santagati, Silverstone, and
  Thompson]{adcock2019programmable}
Jeremy~C Adcock, Caterina Vigliar, Raffaele Santagati, Joshua~W Silverstone,
  and Mark~G Thompson.
\newblock Programmable four-photon graph states on a silicon chip.
\newblock \emph{Nature communications}, 10\penalty0 (1):\penalty0 3528, 2019.

\bibitem[Gottesman and Chuang(1999)]{gottesman1999}
Daniel Gottesman and Isaac~L. Chuang.
\newblock Demonstrating the viability of universal quantum computation using
  teleportation and single-qubit operations.
\newblock \emph{Nature}, 402:\penalty0 390--393, 1999.

\bibitem[Bartlett and Munro(2003)]{bartlett2003}
Stephen~D. Bartlett and William~J. Munro.
\newblock Quantum teleportation of optical quantum gates.
\newblock \emph{Phys. Rev. Lett.}, 90:\penalty0 117901, 2003.

\bibitem[Gu et~al.(2009)Gu, Weedbrook, Menicucci, Ralph, and van Loock]{gu2009}
Mile Gu, Christian Weedbrook, Nicolas~C. Menicucci, Timothy~C. Ralph, and Peter
  van Loock.
\newblock Quantum computing with continuous-variable clusters.
\newblock \emph{Phys. Rev. A}, 79:\penalty0 062318, 2009.

\bibitem[Asavanant et~al.(2019)Asavanant, Shiozawa, Yokoyama,
  Charoensombutamon, Emura, Alexander, Takeda, Yoshikawa, Menicucci, Yonezawa,
  and Furusawa]{asavanant2019}
Warit Asavanant, Yu~Shiozawa, Shota Yokoyama, Baramee Charoensombutamon, Hiroki
  Emura, Rafael~N. Alexander, Shuntaro Takeda, Jun-ichi Yoshikawa, Nicolas~C.
  Menicucci, Hidehiro Yonezawa, and Akira Furusawa.
\newblock Generation of time-domain-multiplexed two-dimensional cluster state.
\newblock \emph{Science}, 366:\penalty0 373--376, 2019.

\bibitem[Kashiwazaki et~al.(2020)Kashiwazaki, Takanashi, Yamashima, Kazama,
  Enbutsu, Kasahara, Umeki, and Furusawa]{kashiwazaki2020}
Takahiro Kashiwazaki, Naoto Takanashi, Taichi Yamashima, Takushi Kazama, Koji
  Enbutsu, Ryoichi Kasahara, Takeshi Umeki, and Akira Furusawa.
\newblock Continuous-wave 6-{dB}-squeezed light with 2.5-{THz}-bandwidth from
  single-mode {PPLN} waveguide.
\newblock \emph{APL Photonics}, 5:\penalty0 036104, 2020.

\bibitem[Nehra et~al.(2022)Nehra, Sekine, Ledezma, Guo, Gray, Roy, and
  Marandi]{nehra2022}
Rajveer Nehra, Ryoto Sekine, Luis Ledezma, Qiushi Guo, Robert~M. Gray, Arkadev
  Roy, and Alireza Marandi.
\newblock Few-cycle vacuum squeezing in nanophotonics.
\newblock \emph{Science}, 377:\penalty0 1333--1337, 2022.

\bibitem[Kashiwazaki et~al.(2023)Kashiwazaki, Yamashima, Enbutsu, Kazama,
  Inoue, Fukui, Endo, Umeki, and Furusawa]{kashiwazaki2023}
Takahiro Kashiwazaki, Taichi Yamashima, Koji Enbutsu, Takushi Kazama, Asuka
  Inoue, Kosuke Fukui, Mamoru Endo, Takeshi Umeki, and Akira Furusawa.
\newblock Over-8-{dB} squeezed light generation by a broadband waveguide
  optical parametric amplifier toward fault-tolerant ultra-fast quantum
  computers.
\newblock \emph{Appl. Phys. Lett.}, 122:\penalty0 234003, 2023.

\bibitem[Yamashima et~al.(2025)Yamashima, Kashiwazaki, Suzuki, Nehra, Nakamura,
  Inoue, Umeki, Takase, Asavanant, Endo, and Furusawa]{yamashima2025}
Taichi Yamashima, Takahiro Kashiwazaki, Takumi Suzuki, Rajveer Nehra, Tomohiro
  Nakamura, Asuka Inoue, Takeshi Umeki, Kan Takase, Warit Asavanant, Mamoru
  Endo, and Akira Furusawa.
\newblock All-optical measurement-device-free feedforward enabling ultra-fast
  quantum information processing.
\newblock \emph{Opt. Express}, 33:\penalty0 5769--5780, 2025.

\bibitem[Eldan et~al.(2026)Eldan, Gillon, Lagemi, Furman, and
  Pe’er]{eldan2026multiplexed}
Alon Eldan, Ofek Gillon, Asher Lagemi, Elai~F Furman, and Avi Pe’er.
\newblock Multiplexed processing of quantum information across an ultrawide
  optical bandwidth.
\newblock \emph{Science Advances}, 12\penalty0 (11):\penalty0 eadw5085, 2026.

\bibitem[Liu et~al.(2026)Liu, Su, Deng, Gong, Gu, Tang, Jia, Wei, Song, Wang,
  et~al.]{liu2026gaussian}
Hua-Liang Liu, Hao Su, Yu-Hao Deng, Si-Qiu Gong, Yi-Chao Gu, Hao-Yang Tang,
  Meng-Hao Jia, Qian Wei, Yu-Kun Song, Dong-Zhou Wang, et~al.
\newblock Gaussian boson sampling with 1,024 squeezed states in 8,176 modes.
\newblock \emph{Nature}, pages 1--6, 2026.

\bibitem[Konno et~al.(2024)Konno, Asavanant, Hanamura, Nagayoshi, Fukui,
  Sakaguchi, Ide, China, Yabuno, Miki, et~al.]{konno2024logical}
Shunya Konno, Warit Asavanant, Fumiya Hanamura, Hironari Nagayoshi, Kosuke
  Fukui, Atsushi Sakaguchi, Ryuhoh Ide, Fumihiro China, Masahiro Yabuno,
  Shigehito Miki, et~al.
\newblock Logical states for fault-tolerant quantum computation with
  propagating light.
\newblock \emph{Science}, 383\penalty0 (6680):\penalty0 289--293, 2024.

\bibitem[Asavanant et~al.(2021)Asavanant, Charoensombutamon, Yokoyama, Ebihara,
  Nakamura, Alexander, Endo, Yoshikawa, Menicucci, Yonezawa,
  et~al.]{asavanant2021time}
Warit Asavanant, Baramee Charoensombutamon, Shota Yokoyama, Takeru Ebihara,
  Tomohiro Nakamura, Rafael~N Alexander, Mamoru Endo, Jun-ichi Yoshikawa,
  Nicolas~C Menicucci, Hidehiro Yonezawa, et~al.
\newblock Time-domain-multiplexed measurement-based quantum operations with
  25-mhz clock frequency.
\newblock \emph{Physical Review Applied}, 16\penalty0 (3):\penalty0 034005,
  2021.

\bibitem[Tasker et~al.(2021)Tasker, Frazer, Ferranti, Allen, Brunel, Tanzilli,
  D'Auria, and Matthews]{tasker2021}
Joel~F. Tasker, Jonathan Frazer, Giacomo Ferranti, Euan~J. Allen,
  L{\'e}andre~F. Brunel, S{\'e}bastien Tanzilli, Virginia D'Auria, and Jonathan
  C.~F. Matthews.
\newblock Silicon photonics interfaced with integrated electronics for 9 {GHz}
  measurement of squeezed light.
\newblock \emph{Nature Photonics}, 15:\penalty0 11--15, 2021.
\newblock \doi{10.1038/s41566-020-00715-5}.

\bibitem[Bruynsteen et~al.(2021)Bruynsteen, Vanhoecke, Bauwelinck, and
  Yin]{bruynsteen2021integrated}
C{\'e}dric Bruynsteen, Michael Vanhoecke, Johan Bauwelinck, and Xin Yin.
\newblock Integrated balanced homodyne photonic--electronic detector for beyond
  20 ghz shot-noise-limited measurements.
\newblock \emph{Optica}, 8\penalty0 (9):\penalty0 1146--1152, 2021.

\bibitem[Inoue et~al.(2023)Inoue, Kashiwazaki, Yamashima, Takanashi, Kazama,
  Enbutsu, Watanabe, Umeki, Endo, and Furusawa]{inoue202243}
Asuka Inoue, Takahiro Kashiwazaki, Taichi Yamashima, Naoto Takanashi, Takushi
  Kazama, Koji Enbutsu, Kei Watanabe, Takeshi Umeki, Mamoru Endo, and Akira
  Furusawa.
\newblock Toward a multi-core ultra-fast optical quantum processor: 43-{GHz}
  bandwidth real-time amplitude measurement of 5-{dB} squeezed light using
  modularized optical parametric amplifier with {5G} technology.
\newblock \emph{Appl. Phys. Lett.}, 122:\penalty0 104001, 2023.
\newblock \doi{10.1063/5.0137641}.

\bibitem[Shaked et~al.(2018)Shaked, Michael, Vered, Bello, Rosenbluh, and
  Pe'er]{shaked2018}
Yaakov Shaked, Yoad Michael, Rafi~Z. Vered, Leon Bello, Michael Rosenbluh, and
  Avi Pe'er.
\newblock Lifting the bandwidth limit of optical homodyne measurement with
  broadband parametric amplification.
\newblock \emph{Nature Communications}, 9:\penalty0 609, 2018.
\newblock \doi{10.1038/s41467-018-03083-5}.

\bibitem[Williams et~al.(2025)Williams, Sendonaris, Nehra, Gray, Sekine,
  Ledezma, and Marandi]{williams2025}
James Williams, Elina Sendonaris, Rajveer Nehra, Robert~M. Gray, Ryoto Sekine,
  Luis Ledezma, and Alireza Marandi.
\newblock Ultrafast all-optical measurement of squeezed vacuum in a lithium
  niobate nanophotonic circuit.
\newblock \emph{Phys. Rev. Research}, 7:\penalty0 043006, 2025.

\bibitem[Kalash and Chekhova(2023)]{kalash2023}
Mahmoud Kalash and Maria~V. Chekhova.
\newblock Wigner function tomography via optical parametric amplification.
\newblock \emph{Optica}, 10\penalty0 (9):\penalty0 1142--1146, 2023.
\newblock \doi{10.1364/OPTICA.488697}.

\bibitem[Zhu et~al.(2021)Zhu, Shao, Yu, Cheng, Desiatov, Xin, Hu, Holzgrafe,
  Ghosh, Shams-Ansari, Puma, Sinclair, Reimer, Zhang, and Lon{\v c}ar]{zhu2021}
Di~Zhu, Linbo Shao, Mengjie Yu, Rebecca Cheng, Boris Desiatov, C.~J. Xin,
  Yaowen Hu, Jeffrey Holzgrafe, Soumya Ghosh, Amirhassan Shams-Ansari, Eric
  Puma, Neil Sinclair, Christian Reimer, Mian Zhang, and Marko Lon{\v c}ar.
\newblock Integrated photonics on thin-film lithium niobate.
\newblock \emph{Adv. Opt. Photon.}, 13:\penalty0 242--352, 2021.

\bibitem[Boes et~al.(2023)Boes, Chang, Langrock, Yu, Zhang, Lin, Lon{\v c}ar,
  Fejer, Bowers, and Mitchell]{boes2023}
Andreas Boes, Lin Chang, Carsten Langrock, Mengjie Yu, Mian Zhang, Qiang Lin,
  Marko Lon{\v c}ar, Martin Fejer, John Bowers, and Arnan Mitchell.
\newblock Lithium niobate photonics: Unlocking the electromagnetic spectrum.
\newblock \emph{Science}, 379:\penalty0 eabj4396, 2023.

\bibitem[Stokowski et~al.(2023)Stokowski, Dean, Hwang, Park, Celik, McKenna,
  Jankowski, Langrock, Ansari, Fejer, and Safavi-Naeini]{stokowski2023}
Hubert~S. Stokowski, Devin~J. Dean, Alexander~Y. Hwang, Taewon Park, Oguz~Tolga
  Celik, Timothy~P. McKenna, Marc Jankowski, Carsten Langrock, Vahid Ansari,
  M.~M. Fejer, and Amir~H. Safavi-Naeini.
\newblock Integrated quantum optical phase sensor in thin film lithium niobate.
\newblock \emph{Nat. Commun.}, 14:\penalty0 3355, 2023.

\bibitem[Ledezma et~al.(2022)Ledezma, Sekine, Guo, Nehra, Jahani, and
  Marandi]{ledezma2022}
Luis Ledezma, Ryoto Sekine, Qiushi Guo, Rajveer Nehra, Saman Jahani, and
  Alireza Marandi.
\newblock Intense optical parametric amplification in dispersion-engineered
  nanophotonic lithium niobate waveguides.
\newblock \emph{Optica}, 9:\penalty0 303--308, 2022.

\bibitem[Jankowski et~al.(2021)Jankowski, Mishra, and Fejer]{jankowski2022}
Marc Jankowski, Jatadhari Mishra, and M.~M. Fejer.
\newblock Dispersion-engineered nanophotonics: a flexible tool for nonclassical
  light.
\newblock \emph{J. Phys. Photonics}, 3:\penalty0 042005, 2021.

\bibitem[Dean et~al.(2026)Dean, Park, Stokowski, Qi, Robison, Hwang, Herrmann,
  Fejer, and Safavi-Naeini]{dean2026low}
Devin~J Dean, Taewon Park, Hubert~S Stokowski, Luke Qi, Sam Robison,
  Alexander~Y Hwang, Jason~F Herrmann, Martin~M Fejer, and Amir~H
  Safavi-Naeini.
\newblock Low-power integrated optical amplification through second-harmonic
  resonance.
\newblock \emph{Nature}, 649\penalty0 (8099):\penalty0 1159--1164, 2026.

\bibitem[Wang et~al.(2018)Wang, Zhang, Chen, Bertrand, Shams-Ansari,
  Chandrasekhar, Winzer, and Lon{\v c}ar]{wang2018_1}
Cheng Wang, Mian Zhang, Xi~Chen, Maxime Bertrand, Amirhassan Shams-Ansari,
  Sethumadhavan Chandrasekhar, Peter Winzer, and Marko Lon{\v c}ar.
\newblock Integrated lithium niobate electro-optic modulators operating at
  {CMOS}-compatible voltages.
\newblock \emph{Nature}, 562:\penalty0 101--104, 2018.

\bibitem[Arab~Juneghani et~al.(2023)Arab~Juneghani, Gholipour~Vazimali, Zhao,
  Chen, Le, Chen, Ordouie, Fontaine, and Fathpour]{arab2023thin}
Farzaneh Arab~Juneghani, Milad Gholipour~Vazimali, Jie Zhao, Xi~Chen, Son~Thai
  Le, Haoshuo Chen, Ehsan Ordouie, Nicolas~K Fontaine, and Sasan Fathpour.
\newblock Thin-film lithium niobate optical modulators with an extrapolated
  bandwidth of 170 ghz.
\newblock \emph{Advanced Photonics Research}, 4\penalty0 (1):\penalty0 2200216,
  2023.

\bibitem[Suzuki et~al.(2026)Suzuki, Hoshi, Kawasaki, Oki, Ichii, Nagayoshi,
  Takahashi, Kashiwazaki, Yamashima, Inoue, Umeki, Sonoyama, Takase, Asavanant,
  Endo, and Furusawa]{suzuki2026}
Takumi Suzuki, Takaya Hoshi, Akito Kawasaki, Shotaro Oki, Konhi Ichii, Hironari
  Nagayoshi, Kazuma Takahashi, Takahiro Kashiwazaki, Taichi Yamashima, Asuka
  Inoue, Takeshi Umeki, Tatsuki Sonoyama, Kan Takase, Warit Asavanant, Mamoru
  Endo, and Akira Furusawa.
\newblock Ultrafast all-optical quantum teleportation, 2026.
\newblock arXiv:2604.14959.

\bibitem[Nehra et~al.(2026)Nehra, Oh, Jiang, and Marandi]{nehra2026all}
Rajveer Nehra, Changhun Oh, Liang Jiang, and Alireza Marandi.
\newblock All-optical loss-tolerant distributed quantum sensing.
\newblock \emph{npj Quantum Information}, 12\penalty0 (1):\penalty0 18, 2026.

\bibitem[Tripathi et~al.(2026)Tripathi, Bullock, Thapalia, Kulkarni,
  Balalhabashi, Kwolek, Behzadfar, Hirota, Eto, Tsuchida, Beaudoin, Fathpour,
  and Nehra]{tripathi2026}
Aditya Tripathi, Michael~S. Bullock, Parash Thapalia, Pooja Kulkarni, Jaber
  Balalhabashi, Robert Kwolek, Shiva Behzadfar, Kazuki Hirota, Shion Eto,
  Rintaro Tsuchida, Liam Beaudoin, Sasan Fathpour, and Rajveer Nehra.
\newblock Sidewall-poled nanophotonic lithium niobate with bidirectional
  characterization, 2026.
\newblock arXiv:2608.20619.

\bibitem[Bullock et~al.(2026)Bullock, Tripathi, Thapalia, Kwolek, Balalhabashi,
  Juneghani, Eto, Fathpour, and Nehra]{bullock2026cleo}
Michael~S. Bullock, Aditya Tripathi, Parash Thapalia, Robert Kwolek, Jaber
  Balalhabashi, Farzaneh~Arab Juneghani, Shion Eto, Sasan Fathpour, and Rajveer
  Nehra.
\newblock Nonlinear characterization of linear loss channels: applications in
  quantum nanophotonics and beyond.
\newblock In \emph{CLEO 2026}, Technical Digest Series. Optica Publishing
  Group, 2026.
\newblock \doi{10.1364/CLEO_SI.2026.SM4E.4}.
\newblock paper SM4E.4.

\bibitem[Guo et~al.(2022)Guo, Shao, He, Luke, Morgan, Sun, Gao, Tzu, Shen,
  Chen, Guo, Yu, Yu, Jafari, Lon{\v c}ar, Zhang, and Beling]{guo2022}
Xiangwen Guo, Linbo Shao, Letian He, Kevin Luke, Jesse Morgan, Keye Sun, Jizhao
  Gao, Ta-Ching Tzu, Yang Shen, Dachuan Chen, Bingtian Guo, Fengqiao Yu,
  Qianhuan Yu, Mona Jafari, Marko Lon{\v c}ar, Mian Zhang, and Andreas Beling.
\newblock High-performance modified uni-traveling carrier photodiode integrated
  on a thin-film lithium niobate platform.
\newblock \emph{Photonics Research}, 10\penalty0 (6):\penalty0 1338--1343,
  2022.
\newblock \doi{10.1364/PRJ.455969}.

\bibitem[Kwolek et~al.(2026)Kwolek, Thapalia, Tripathi, Kulkarni, Balalhabashi,
  Juneghani, Bullock, Vo, Fathpour, and Nehra]{kwolek2026ultra}
Robert Kwolek, Parash Thapalia, Aditya Tripathi, Pooja Kulkarni, Jaber
  Balalhabashi, Farzaneh~Arab Juneghani, Michael~S. Bullock, Oanh~Hoang Vo,
  Sasan Fathpour, and Rajveer Nehra.
\newblock Ultra-broadband, low-loss wavelength combiners and filters: Novel
  designs and experiments in thin-film lithium niobate.
\newblock \emph{arXiv preprint arXiv:2603.27034}, 2026.

\bibitem[Franken et~al.(2026)Franken, Ghosh, Rodrigues, Yang, Xin, Lu, Witt,
  Joe, Wiederhecker, Boller, and Lončar]{Franken2026}
C.~A.~A. Franken, S.~S. Ghosh, C.~C. Rodrigues, J.~Yang, C.~J. Xin, S.~Lu,
  D.~Witt, G.~Joe, G.~S. Wiederhecker, K.-J. Boller, and M.~Lončar.
\newblock Milliwatt-level uv generation using sidewall poled lithium niobate.
\newblock \emph{Nature Communications}, 17\penalty0 (1), April 2026.
\newblock ISSN 2041-1723.
\newblock \doi{10.1038/s41467-026-68524-y}.
\newblock URL \url{http://dx.doi.org/10.1038/s41467-026-68524-y}.

\bibitem[Caves(1982)]{caves1982}
Carlton~M. Caves.
\newblock Quantum limits on noise in linear amplifiers.
\newblock \emph{Phys. Rev. D}, 26:\penalty0 1817--1839, 1982.

\bibitem[Hirota et~al.(2026)Hirota, Bullock, Thapalia, Tripathi, Balalhabashi,
  Kwolek, Kulkarni, Eto, Tsuchida, Fathpour, and Nehra]{hirota2026}
Kazuki Hirota, Michael~S. Bullock, Parash Thapalia, Aditya Tripathi, Jaber
  Balalhabashi, Robert Kwolek, Pooja Kulkarni, Shion Eto, Rintaro Tsuchida,
  Sasan Fathpour, and Rajveer Nehra.
\newblock Continuous-wave squeezing with on-chip pump generation in a high-gain
  lithium niobate circuit, 2026.
\newblock arXiv:2612.20722.

\bibitem[Chen et~al.(2026)Chen, Liu, Koehler, Tabatabaei, Guo, Sun, Yang, Wang,
  Beling, and Yi]{chen2026universal}
Haoran Chen, Ruxuan Liu, Gedalia~Y Koehler, Fatemehsadat Tabatabaei, Xiangwen
  Guo, Shuman Sun, Zijiao Yang, Beichen Wang, Andreas Beling, and Xu~Yi.
\newblock Universal loss and gain characterization inside photonic integrated
  circuits.
\newblock \emph{Nature Photonics}, 20\penalty0 (4):\penalty0 386--391, 2026.

\bibitem[Wu et~al.(2026)Wu, Mehrabad, Yu, and Englund]{wu2026breaking}
Bo-Han Wu, Mahmoud~Jalali Mehrabad, Mengjie Yu, and Dirk Englund.
\newblock Breaking on/off-coupling loss degeneracies via bidirectional
  nonlinear optics.
\newblock \emph{Physical Review Applied}, 26\penalty0 (1):\penalty0 014053,
  2026.

\bibitem[Westcott et~al.(2026)Westcott, Tabatabaei, Guo, Yang, Yi, and
  Beling]{Westcott2026HeterogeneousPhotodiodes}
B.~Westcott, F.~Tabatabaei, X.~Guo, Z.~Yang, X.~Yi, and A.~Beling.
\newblock Heterogeneously integrated waveguide photodiodes on silicon nitride
  with offset metal contact for high quantum efficiency.
\newblock In \emph{CLEO 2026}, Technical Digest Series, page STh3B.3. Optica
  Publishing Group, 2026.

\bibitem[Furusawa et~al.(1998)Furusawa, S{\o}rensen, Braunstein, Fuchs, Kimble,
  and Polzik]{furusawa1998}
A.~Furusawa, J.~L. S{\o}rensen, S.~L. Braunstein, C.~A. Fuchs, H.~J. Kimble,
  and E.~S. Polzik.
\newblock Unconditional quantum teleportation.
\newblock \emph{Science}, 282:\penalty0 706--709, 1998.

\bibitem[Chen and Ou(2020)]{chen2020}
Xin Chen and Z.~Y. Ou.
\newblock Parametric amplifier for {Bell} measurement in continuous-variable
  quantum state teleportation.
\newblock \emph{Phys. Rev. A}, 102:\penalty0 032407, 2020.
\newblock \doi{10.1103/PhysRevA.102.032407}.

\bibitem[Jankowski et~al.(2020)Jankowski, Langrock, Desiatov, Marandi, Wang,
  Zhang, Phillips, Lon{\v c}ar, and Fejer]{jankowski2020}
Marc Jankowski, Carsten Langrock, Boris Desiatov, Alireza Marandi, Cheng Wang,
  Mian Zhang, Christopher~R. Phillips, Marko Lon{\v c}ar, and M.~M. Fejer.
\newblock Ultrabroadband nonlinear optics in nanophotonic periodically poled
  lithium niobate waveguides.
\newblock \emph{Optica}, 7:\penalty0 40--46, 2020.

\bibitem[Alexander et~al.(2018)Alexander, Yokoyama, Furusawa, and
  Menicucci]{alexander2018}
Rafael~N. Alexander, Shota Yokoyama, Akira Furusawa, and Nicolas~C. Menicucci.
\newblock Universal quantum computation with temporal-mode bilayer square
  lattices.
\newblock \emph{Phys. Rev. A}, 97:\penalty0 032302, 2018.
\newblock \doi{10.1103/PhysRevA.97.032302}.

\bibitem[Li et~al.(2020)Li, Liu, Huo, Cui, Feng, Li, and Ou]{li2020}
Jiamin Li, Yuhong Liu, Nan Huo, Liang Cui, Sheng Feng, Xiaoying Li, and Z.~Y.
  Ou.
\newblock Measuring continuous-variable quantum entanglement with
  parametric-amplifier-assisted homodyne detection.
\newblock \emph{Phys. Rev. A}, 101:\penalty0 053801, 2020.
\newblock \doi{10.1103/PhysRevA.101.053801}.

\bibitem[Kawasaki et~al.(2024)Kawasaki, Ide, Brunel, Suzuki, Nehra, Nakashima,
  Kashiwazaki, Inoue, Umeki, China, Yabuno, Miki, Terai, Yamashima, Sakaguchi,
  Takase, Endo, Asavanant, and Furusawa]{kawasaki2024}
Akito Kawasaki, Ryuhoh Ide, Hector Brunel, Takumi Suzuki, Rajveer Nehra,
  Katsuki Nakashima, Takahiro Kashiwazaki, Asuka Inoue, Takeshi Umeki, Fumihiro
  China, Masahiro Yabuno, Shigehito Miki, Hirotaka Terai, Taichi Yamashima,
  Atsushi Sakaguchi, Kan Takase, Mamoru Endo, Warit Asavanant, and Akira
  Furusawa.
\newblock Broadband generation and tomography of non-{Gaussian} states for
  ultra-fast optical quantum processors.
\newblock \emph{Nat. Commun.}, 15:\penalty0 9075, 2024.
\newblock \doi{10.1038/s41467-024-53408-w}.

\bibitem[Thiel et~al.(2026)Thiel, Shen, Venneberg, Guidry, Arnaud, Slater,
  Wang, Li, Castro, Pang, Meunier, Patel, Shen, Morin, Kudelin, Song, Asawa,
  Bowers, Vahala, Mavalvala, Yin, Bowers, Tran, Komljenovic, and
  Moody]{thiel2026}
Lillian Thiel, Boqiang Shen, Jasper~R Venneberg, Melissa~A Guidry, Nic Arnaud,
  Adam Slater, Lucas Wang, Xuefeng Li, Joshua~E Castro, Yiming Pang, Max
  Meunier, Sahil~D Patel, Yang Shen, Theodore Morin, Igor Kudelin, Bowen Song,
  Kaustubh Asawa, John~E Bowers, Kerry Vahala, Nergis Mavalvala, Xinghui Yin,
  Steven~M Bowers, Minh~A Tran, Tin Komljenovic, and Galan Moody.
\newblock Wafer-scale {III}--{V}-on-silicon nitride quantum photonic platform.
\newblock \emph{Nature}, 660\penalty0 (8143):\penalty0 78--84, 2026.
\newblock \doi{10.1038/s41586-026-11355-0}.

\bibitem[Braunstein et~al.(2000)Braunstein, Fuchs, and Kimble]{braunstein2000}
Samuel~L. Braunstein, Christopher~A. Fuchs, and H.~J. Kimble.
\newblock Criteria for continuous-variable quantum teleportation.
\newblock \emph{J. Mod. Opt.}, 47:\penalty0 267--278, 2000.

\bibitem[Grosshans and Grangier(2001)]{grosshans2001}
Fr{\'e}d{\'e}ric Grosshans and Philippe Grangier.
\newblock Quantum cloning and teleportation criteria for continuous quantum
  variables.
\newblock \emph{Phys. Rev. A}, 64:\penalty0 010301, 2001.

\bibitem[Yukawa et~al.(2008)Yukawa, Benichi, and Furusawa]{yukawa2008}
Mitsuyoshi Yukawa, Hugo Benichi, and Akira Furusawa.
\newblock High-fidelity continuous-variable quantum teleportation toward
  multistep quantum operations.
\newblock \emph{Physical Review A}, 77:\penalty0 022314, 2008.
\newblock \doi{10.1103/PhysRevA.77.022314}.

\bibitem[Zhao et~al.(2023)Zhao, Jeng, Conlon, Tserkis, Shajilal, Liu, Ralph,
  Assad, and Lam]{zhao2023}
Jie Zhao, Hao Jeng, Lorc{\'a}n~O. Conlon, Spyros Tserkis, Biveen Shajilal, Kui
  Liu, Timothy~C. Ralph, Syed~M. Assad, and Ping~Koy Lam.
\newblock Enhancing quantum teleportation efficacy with noiseless linear
  amplification.
\newblock \emph{Nat. Commun.}, 14:\penalty0 4745, 2023.
\newblock \doi{10.1038/s41467-023-40438-z}.

\bibitem[Zhang et~al.(2017)Zhang, Wang, Cheng, Shams-Ansari, and Lon{\v
  c}ar]{zhang2017optica}
Mian Zhang, Cheng Wang, Rebecca Cheng, Amirhassan Shams-Ansari, and Marko
  Lon{\v c}ar.
\newblock Monolithic ultra-high-{Q} lithium niobate microring resonator.
\newblock \emph{Optica}, 4:\penalty0 1536--1537, 2017.

\bibitem[Gottesman et~al.(2001)Gottesman, Kitaev, and Preskill]{gkp2001}
Daniel Gottesman, Alexei Kitaev, and John Preskill.
\newblock Encoding a qubit in an oscillator.
\newblock \emph{Phys. Rev. A}, 64:\penalty0 012310, 2001.

\bibitem[Fukui et~al.(2018)Fukui, Tomita, Okamoto, and Fujii]{fukui2018}
Kosuke Fukui, Akihisa Tomita, Atsushi Okamoto, and Keisuke Fujii.
\newblock High-threshold fault-tolerant quantum computation with analog quantum
  error correction.
\newblock \emph{Phys. Rev. X}, 8:\penalty0 021054, 2018.

\bibitem[Beaudoin et~al.(2025)Beaudoin, Hirota, Suraj, Badbaria, Kwolek, Dill,
  and Nehra]{beaudoin2025towards}
Liam Beaudoin, Kazuki Hirota, Suraj, Manthan Badbaria, Robert Kwolek, Josiah
  Dill, and Rajveer Nehra.
\newblock Towards {$>15$~dB} continuous-wave squeezed light generation and
  measurement in lithium niobate nanophotonics.
\newblock In \textit{CLEO: Applications and Technology}, JPS200\_211 (Optica
  Publishing Group), 2025.

\bibitem[Houde et~al.(2025)Houde, Beaudoin, Kwolek, Hirota, Nehra, and
  Quesada]{houde2025ultrashort}
Martin Houde, Liam Beaudoin, Robert Kwolek, Kazuki Hirota, Rajveer Nehra, and
  Nicol{\'a}s Quesada.
\newblock Ultrashort-pulse-pumped, single-mode type-0 squeezers in lithium
  niobate nanophotonics.
\newblock \emph{Optica Quantum}, 3\penalty0 (6):\penalty0 560--568, 2025.

\end{thebibliography}

\section*{Acknowledgements}
This work was supported in part by the DARPA INSPIRED Program (D24AC00154-00). The views, opinions, and/or findings expressed are those of the author(s) and should not be interpreted as representing the official views or policies of the U.S. Government or any agency thereof. R.N. acknowledges support from the College of Engineering at the University of Massachusetts Amherst. The UCF contribution is partially supported by the NSF Industry--University Cooperative Research Center (IUCRC) EPICA program.
RN thanks Drs. Justin Cohen, James Williams, Edwin Ng, and Mamoru Endo for fruitful discussions.

\section*{Author contributions}  M.B. performed the measurements and data analysis, with contributions from K.H., A.T., S.E., and R.T. R.K. designed the pump filter and prepared the device layouts. P.T. and P.K. fabricated the waveguide devices under the guidance of S.F. A.T. and J.B. developed the poling, metal removal, and polishing procedures. M.M. and X.G. designed and fabricated the photodiodes under the guidance of A.B., and M.M. characterized them.
M.B. and R.N. wrote the manuscript with input from all authors. R.N. conceived and supervised the project.

\section*{Competing interests} The authors declare no competing interests.

\end{document}